\documentclass[aps,prd,twocolumn,10pt,superscriptaddress,nofootinbib,bibnotes,longbibliography]{revtex4-1}

\usepackage{amssymb}
\usepackage{graphicx}
\usepackage{amsmath}
\usepackage{hyperref}
\usepackage{subfigure}
\usepackage{multirow}
\usepackage{setspace}
\usepackage{verbatim}
\usepackage{float}
\usepackage{color}
\usepackage{ulem}
\usepackage[utf8]{inputenc}
\usepackage[table,xcdraw]{xcolor}
\usepackage{makecell}
\usepackage{url}
\usepackage{bm}
\usepackage{placeins}
\usepackage{slashed}

\begin{document}

\title{Nonlinear gravitational backreactions on the cosmological constant problem}

\author{Qingdi Wang}
\email{qingdi@xjtu.edu.cn}
\affiliation{School of Physics,
Xi'an Jiaotong University, Xi'an, Shaanxi 710049, China}

\author{Shao-Jiang Wang}
\email{schwang@itp.ac.cn}
\affiliation{Institute of Theoretical Physics, Chinese Academy of Sciences (CAS), Beijing 100190, China}
\affiliation{Asia Pacific Center for Theoretical Physics (APCTP), Pohang 37673, Korea}

\begin{abstract}
The cosmological constant problem is conventionally formulated in terms of the mean vacuum stress-energy. We examine how nonlinear gravitational backreaction from vacuum fluctuations enters this formulation, and show why controlling this mean alone is insufficient to establish a small macroscopic gravitational response. Within a classical description of a fluctuating source, macroscopic spatial averaging of the nonlinear gravitational field equations yields domain-averaged Friedmann equations for the expansion and acceleration of the volume-defined scale factor. This nonlinearity generates corrections beyond the mean vacuum contribution, including terms involving the volume-averaged source fluctuation, spatial curvature, shear, and the variance of the local expansion rate. Heuristic power counting suggests contributions to these additional correction terms are on the order of $G^2\Lambda^6$ from stress-energy fluctuations and $G\Lambda^4$ from intrinsic geometric fluctuations, where $G$ is Newton's constant and $\Lambda$ is a high-energy new-physics scale. The individual largeness of these terms and their sensitivity to high-energy physics naturally suggest a large, $\Lambda$-sensitive net correction, unless some exact correlations force it to be small. A complete resolution must therefore demonstrate such correlations or suppression of these nonlinear corrections as well as control of the mean.
\end{abstract}
\maketitle

\section{Introduction}

In the conventional formulation of the cosmological constant problem, vacuum energy density is assumed constant and thus has the same gravitational effect as a cosmological constant. Cosmological observations therefore constrain the sum of the bare cosmological constant in the field equations and the contribution from the mean vacuum energy; they do not determine either separately~\cite{Weinberg:1988cp,Carroll:2000fy,Martin:2012bt}. The puzzle is why this sum is so small when quantum fields can contribute amounts much larger than the value inferred from cosmic expansion. One can choose the bare cosmological constant to reproduce that value at a given order in perturbation theory, but at the price of extreme fine-tuning. What calls for further explanation is why the value remains small when we include further quantum corrections, without having to adjust the cancellations again through repeated fine-tuning~\cite{Padilla:2015aaa,Burgess:2013ara}.

Suppose that a mechanism already accounts for the small gravitational effect of the mean vacuum energy. A further question remains: what cosmic expansion would we find on large scales when considering the fluctuations in local vacuum stress-energy? Subtracting a constant from an energy density changes its mean but leaves its fluctuations unchanged. Since the Einstein equations are highly nonlinear, solving them with the mean stress as the source need not give the same large-scale expansion as allowing gravity to respond to the local stress-energy fluctuations and then averaging. Furthermore, intrinsic fluctuations in gravity itself can generate nonzero nonlinear effects. This observation leaves open both the size and the sign of the difference.

Earlier work has explored several aspects of these fluctuations. Padmanabhan examined the energy fluctuations that remain after subtraction of the vacuum mean~\cite{Padmanabhan:2004qc}, and other authors studied the curvature that vacuum fluctuations may induce~\cite{Wang:2008xta,Santos:2010gt}. Wang, Zhu, and Unruh proposed that rapid local spacetime oscillations driven by vacuum fluctuations could induce the slow accelerated expansion on large scales~\cite{Wang:2017oiy}. Cree et al. tested the sensitivity of this behavior to the assumed matter content~\cite{Cree:2018mcx}; subsequent work examined local cycles of expansion and contraction and the role of fluctuations in the geometry itself~\cite{Wang:2019mbh,Wang:2019mee}. Carlip approached the question from the geometry, constructing examples in which neighboring regions expand and contract even in the presence of a large cosmological constant, and examining whether the small average expansion can persist~\cite{Carlip:2018zsk,Carlip:2019mba,Carlip:2021lau,Carlip:2021oso,Carlip:2022pyh}. Firouzjahi investigated when vacuum energy can be treated as uniform on the scale of a horizon~\cite{Firouzjahi:2022xxb} and studied its fluctuations in black-hole backgrounds~\cite{Firouzjahi:2022vij}. In de Sitter space, Firouzjahi and Sheikhahmadi found that fluctuations in the vacuum energy density of a scalar field can be comparable to its mean~\cite{Firouzjahi:2023wbe}.

Here, we ask what a proposed cancellation of vacuum stress-energy would have to explain about the expansion of a large region. We follow freely falling observers and use the macroscopic volume of the region they enclose to define its overall scale factor, even when different parts expand or contract at different rates~\cite{Buchert:1999er}. Within a classical description of gravity with a fluctuating source, we compare the expansion rate and acceleration of that scale factor with the expansion rate and acceleration inferred from the mean vacuum stress-energy alone. We find that additional nonlinear correction terms must emerge when fluctuations are present. This gives a consistency requirement: once a proposal accounts for the mean, do its dynamics also keep the combined effect of these fluctuation-induced corrections to the region's expansion small? The requirement allows different terms to offset one another. Estimates of their individual sizes can identify where short-distance physics may matter; establishing the net effect requires following how matter and geometry evolve together.

\section{Cosmological constant problem}

The conventional formulation of the cosmological constant problem adopts a semiclassical gravity framework, where geometry is classical, and its source at each spacetime point is the quantum expectation value of the stress-energy tensor at that point. Let $g_{\mu\nu}$ denote the spacetime metric, $G_{\mu\nu}$ its Einstein tensor, and $T_{\mu\nu}$ the matter stress-energy tensor. We write $\langle\cdot\rangle$ for the expectation value in the reference vacuum state. With Newton's constant $G$, bare cosmological constant $\lambda_b$, and units $\hbar=c=1$, the field equations read
\begin{equation}
G_{\mu\nu}+\lambda_b g_{\mu\nu}=8\pi G\langle T_{\mu\nu}\rangle .
\label{sce}
\end{equation}
For a Lorentz-invariant vacuum, there is no preferred rest frame. Its mean stress is proportional to the metric, with constant energy density $\langle\rho\rangle$ and pressure $-\langle\rho\rangle$. Moving this source to the left of Eq.~\eqref{sce} shifts the coefficient of the metric to an effective cosmological constant $\lambda_{\mathrm{eff}}$:
\begin{align}
\langle T_{\mu\nu}\rangle &=-\langle\rho\rangle g_{\mu\nu},
\label{vacuum equation of state}\\
\lambda_{\mathrm{eff}} &=\lambda_b+8\pi G\langle\rho\rangle.
\label{effective cosmological constant}
\end{align}

To see what this sum controls, consider a spatially flat Friedmann--Lema\^itre--Robertson--Walker (FLRW) spacetime. Let $t$ be proper time, $x^i$ comoving spatial coordinates, $\delta_{ij}$ the Euclidean metric, and $a(t)$ the scale factor. The line element is
\begin{equation}
\mathrm{d}s^2=-\mathrm{d}t^2+a^2(t)\delta_{ij}\mathrm{d}x^i\mathrm{d}x^j.
\label{FLRW}
\end{equation}
Choose a macroscopic spatial domain $\mathcal D$ whose boundary moves with observers normal to spatial slices of equal proper time $t$. Use spatial coordinates $\mathbf{x}=(x^1,x^2,x^3)$ that remain fixed along their trajectories. The domain has fixed coordinate volume $V_c\equiv\int_{\mathcal D}\mathrm{d}^3x$ and evolving proper volume $V_{\mathcal D}\equiv a^3 V_c$. Writing $H=\dot a/a$ for the expansion rate, with dots denoting proper-time derivatives, the vacuum equations give $3H^2=3\ddot a/a=\lambda_{\mathrm{eff}}$. Thus, the expansion rate and acceleration of $V_\mathcal{D}$ probe the sum in Eq.~\eqref{effective cosmological constant}. If $\Lambda$ is the highest energy scale retained in the effective description, the familiar dimensional estimate for the vacuum contribution is $G\langle\rho\rangle\sim G\Lambda^4$~\cite{Weinberg:1988cp,Carroll:2000fy}. This characterizes sensitivity to short distances; it does not predict the measured sum. The problem is to explain why that sum is small compared with typical quantum contributions and why it stays small when further corrections are included~\cite{Padilla:2015aaa,Burgess:2013ara}.

What happens to the source when its mean is canceled? Define the local deviation $\Delta T_{\mu\nu}=T_{\mu\nu}-\langle T_{\mu\nu}\rangle$. The vacuum is not an eigenstate of a local stress component sampled over a finite spacetime region, so measurements of that component can fluctuate even when its vacuum expectation value is fixed. At fixed state and geometry, shifting the vacuum energy by a constant shifts $T_{\mu\nu}$ and its mean by the same amount. It leaves the deviation, and hence the correlations of deviations at different points, unchanged~\cite{Hu:2008rga}. For later estimates, we take the spatial and temporal resolution to be of order $\Lambda^{-1}$. A simple flat-spacetime estimate for the typical magnitude of a fluctuating stress component at this resolution is~\cite{Wang:2017oiy}
\begin{equation}
|\Delta T_{\mu\nu}|\sim\Lambda^4 .
\label{matterfieldfluctuationmagnitude}
\end{equation}
We use the following classical model to ask how geometry responds. Represent the fluctuating stress by a conserved effective source, denote its departure from the reference mean again by $\Delta T_{\mu\nu}$, and write
\begin{equation}
G_{\mu\nu}+\lambda_{\mathrm{eff}}g_{\mu\nu}=8\pi G\Delta T_{\mu\nu} .
\label{fluctuating Einstein equations}
\end{equation}
This is a modeling assumption, not an equation equating a classical tensor to a quantum operator. Even though the source deviation has zero vacuum mean, the field equations are nonlinear: the expansion obtained from the mean source need not equal the average expansion obtained after solving with the fluctuating source. We therefore need a measure of expansion that also applies when the local geometry varies.

\section{Nonlinear backreaction}

When fluctuations are present, we measure the expansion by following the same volume $V_{\mathcal{D}}$ enclosed by the freely falling observers. The difference is that spacetime now requires a geometry more general than the exact FLRW metric in \eqref{FLRW}. We replace the FLRW spatial metric $a^2\delta_{ij}$ with the general form $g_{ij}$:
\begin{equation}
\mathrm{d}s^2=-\mathrm{d}t^2+g_{ij}(t,\mathbf{x})\,\mathrm{d}x^i\mathrm{d}x^j .
\label{general metric}
\end{equation}
These synchronous coordinates apply before caustics form, that is, before the trajectories intersect and cease to label distinct positions. Caustic formation would not invalidate our conclusion; it would itself be a consequence of the large, nonzero effect of stress-energy fluctuations.

Now the spatially independent factor $a^3$ changes to the spatially dependent factor $J\equiv\sqrt{\det g_{ij}}$, which converts a coordinate volume $\mathrm{d}^3x$ into a proper volume $J\,\mathrm{d}^3x$. The domain also has fixed coordinate volume $V_c\equiv\int_{\mathcal D}\mathrm{d}^3x$, but with an evolving proper volume $V_{\mathcal D}\equiv\int_{\mathcal D}J\,\mathrm{d}^3x=a^3_{\mathcal D}V_c$, where the scale factor $a_{\mathcal D}\equiv(V_{\mathcal D}/V_c)^{1/3}$ measures its size through its volume, without assuming that its shape remains fixed. For any scalar $X$, define the proper-volume average on one slice by
\begin{equation}
\langle X\rangle_{\mathcal D}\equiv\frac{1}{V_{\mathcal D}}\int_{\mathcal D}XJ\,\mathrm{d}^3x .
\label{eq:app-avg-definitions}
\end{equation}
This average compares different locations in one geometry at one time. The vacuum expectation $\langle X\rangle$ refers instead to the state at a given point.

\subsection{Domain-averaged Friedmann equations}

The local volume expansion rate per spatial dimension is $H\equiv\dot J/(3J)$, with dots taken at fixed $\mathbf{x}$. Since the coordinate boundary is fixed, differentiating $V_{\mathcal D}$ gives the domain expansion rate $H_{\mathcal D}\equiv\dot a_{\mathcal D}/a_{\mathcal D}=\langle H\rangle_{\mathcal D}$. Two kinds of nonuniformity affect the acceleration. At a single point, the expansion rates can differ by direction: a small sphere of observers can stretch into an ellipsoid. The expansion tensor $K_{ij}\equiv\dot g_{ij}/2$ describes these rates; its trace-free part, the shear $\sigma_{ij}\equiv K_{ij}-Hg_{ij}$, measures the distortion. Its magnitude enters through the scalar $\sigma^2\equiv\sigma_{ij}\sigma^{ij}/2$, with indices raised by $g^{ij}$. Even if expansion is isotropic at each point, the local rate $H$ can vary from place to place. Its spatial variance is $\operatorname{Var}_{\mathcal D}(H)\equiv\langle H^2\rangle_{\mathcal D}-H_{\mathcal D}^2$. Together they define the kinematical backreaction,
\begin{equation}
\mathcal F_{\mathrm{br}}\equiv 6\operatorname{Var}_{\mathcal D}(H)-2\langle\sigma^2\rangle_{\mathcal D}.
\label{Fbr def}
\end{equation}

Let ${}^{(3)}R$ be the scalar curvature of the spatial slice. The normal observers measure energy density $\rho\equiv T_{00}$ and mean principal pressure $p\equiv g^{ij}T_{ij}/3$; define $f\equiv\rho+3p$, the combination that sources local acceleration. Averaging the Einstein equations over $\mathcal D$ gives the expansion constraint and the acceleration equation, respectively ( Appendix~\ref{app:domain-acceleration}; cf. Ref.~\cite{Buchert:1999er}):
\begin{align}
3H_{\mathcal D}^2
&=\lambda_b+8\pi G\langle\rho\rangle_{\mathcal D}
-\tfrac12\langle{}^{(3)}R\rangle_{\mathcal D}-\tfrac12\mathcal F_{\mathrm{br}},
\label{eq:domain-hamiltonian}\\
3\frac{\ddot a_{\mathcal D}}{a_{\mathcal D}}
&=\lambda_b-4\pi G\langle f\rangle_{\mathcal D}+\mathcal F_{\mathrm{br}} .
\label{eq:domain-acceleration-fluctuations}
\end{align}
The first equation relates the rate of expansion on a given slice to its density, curvature, and kinematics. The second describes how the domain scale factor accelerates. Shear contributes negatively to this acceleration. The positive variance term arises because faster-expanding regions gain a larger share of the volume and hence a larger weight in the domain average. 

For light exchanged between these observers, the measured redshift factor $1+z$ approximately equals the ratio of $a_{\mathcal D}$ at reception to its value at emission when the difference between the optical and domain expansion rates has a small integral along typical signal paths (Appendix~\ref{app:observation}).

\subsection{Separating the mean vacuum contribution}

To compare with the homogeneous vacuum solution, define the source deviations $\Delta\rho\equiv\rho-\langle\rho\rangle$ and $\Delta f\equiv f-\langle f\rangle$. The reference vacuum pressure is $-\langle\rho\rangle$, so $\langle f\rangle=-2\langle\rho\rangle$. The constant part of the source therefore gives the same $\lambda_{\mathrm{eff}}$ in both equations:
\begin{align}
3H_{\mathcal D}^2&=\lambda_{\mathrm{eff}}+8\pi G\langle\Delta\rho\rangle_{\mathcal D}-\tfrac12\langle{}^{(3)}R\rangle_{\mathcal D}-\tfrac12\mathcal F_{\mathrm{br}},
\label{ecc1}\\
3\frac{\ddot a_{\mathcal D}}{a_{\mathcal D}}&=\lambda_{\mathrm{eff}}-4\pi G\langle\Delta f\rangle_{\mathcal D}+\mathcal F_{\mathrm{br}} .
\label{ecc2}
\end{align}
In the spatially flat, homogeneous and isotropic vacuum solution, the source deviations, spatial curvature, shear, and expansion variance all vanish; $a_{\mathcal D}=a$ and both equations give $\lambda_{\mathrm{eff}}$ as in the homogeneous vacuum solution. In a locally inhomogeneous geometry, the two right-hand sides contain different combinations of corrections. Subtracting Eq.~\eqref{ecc1} from Eq.~\eqref{ecc2} cancels the common vacuum term and shows that the difference between the two corrections equals $3\dot H_{\mathcal D}$. For these corrections to mimic a shift of the cosmological constant on this domain, their sums must agree in both equations and remain constant in time. Accounting for a small $\lambda_{\mathrm{eff}}$ leaves a specific question: do those combinations remain small as the region evolves? Eqs.~\eqref{ecc1} and~\eqref{ecc2} are exact in the classical model. Estimating the size of their terms requires additional physical input.

\section{Ultraviolet dependence estimate}
\label{sec:ultraviolet}

How large can the individual corrections in Eqs.~\eqref{ecc1} and~\eqref{ecc2} be? We consider two sources: matter stress fluctuations that induce changes in the metric, and fluctuations intrinsic to the gravitational field. Assume that the background varies slowly across the microscopic length $\Lambda^{-1}$ and that $G\Lambda^2\ll1$, so a weak-field expansion is appropriate. Take the correlation time to be $\tau\sim\Lambda^{-1}$ and estimate the response during one such interval, without resonance or cumulative growth. The estimates below have units of curvature, like $H_{\mathcal D}^2$; they concern individual terms in the averaged equations. Appendix~\ref{app:cutoff-estimates} gives the derivations in detail.

\subsection{Kinematical backreaction terms}

For the matter source, take the characteristic fluctuations of the energy density, of $f$, and of the direction-dependent part of the stress to be of order $\Lambda^4$ [Eq.~\eqref{matterfieldfluctuationmagnitude}]. The local acceleration equation~\eqref{eq:app-local-acceleration} relates $\Delta f$ to a change in the expansion rate, while anisotropic stress enters the shear evolution equation~\eqref{shear evolution}. Each matter forcing term is thus of order $G\Lambda^4$. Acting for a time $\tau$, it can change the corresponding rate by order $G\Lambda^4\tau\sim G\Lambda^3$. If these increments set the typical shear and the spatial spread in $H$, their squares give the following estimates, with the subscript ``$\mathrm{ind}$'' denoting the matter-induced part:
\begin{equation}
\langle\sigma^2\rangle_{\mathcal D,\mathrm{ind}}\sim\operatorname{Var}_{\mathcal D}(H)_{\mathrm{ind}}
\sim G^2\Lambda^6 .
\label{eq:uv-main-quadratic}
\end{equation}
Changes of either sign contribute positively to a mean square. The shear and variance nevertheless enter Eq.~\eqref{Fbr def} with opposite signs and different coefficients. Their estimated scale is smaller than the conventional mean vacuum scale $G\Lambda^4$ by a factor $G\Lambda^2$, but grows more rapidly with the high-energy new-physics scale $\Lambda$. Its smallness relative to the uncanceled mean does not make it negligible relative to the observed acceleration. The estimate exceeds the observed effective cosmological constant for $\Lambda>10^{-20}\,E_{\mathrm{P}}\sim0.1\,\mathrm{GeV}$, where $E_{\mathrm{P}}$ is the Planck energy. Extrapolating to the Planck scale gives an excess of order $10^{120}$. Even $\Lambda=1\,\mathrm{TeV}$, within the experimentally tested energy range of the Standard Model, gives an excess of order $10^{24}$.

For intrinsic fluctuations, the starting point is a fluctuation of the geometry itself. Let $L$ be the resolution length and $L_{\mathrm P}=\sqrt G$ the Planck length. Wheeler's estimate for the characteristic size $\Delta\Gamma$ of a connection fluctuation, which involves first derivatives of the metric in a chosen frame, is $\Delta\Gamma\sim L_{\mathrm P}/L^2$ (Ref.~\cite{Misner:1973prb}, pp.~1192--1193). At $L=\Lambda^{-1}$ this gives $\sqrt G\,\Lambda^2$. Squaring this derivative scale gives a possible intrinsic contribution $G\Lambda^4$ to the shear scalar or the quadratic part of the spatial curvature. Which quantities receive it depends on the distortion. For example, a transverse-traceless metric perturbation can change the shape of a small region without changing its volume to first order. It can therefore produce shear at that order while leaving the linear isotropic expansion unchanged. Its first possible change in $H$ is quadratic in the metric perturbation, giving an expansion variance of order $G^2\Lambda^6$ under the same assumptions (Appendix~\ref{app:cutoff-estimates}; see also Ref.~\cite{Hu:2008rga}).

When both sources are present, a square can also contain a product of one induced and one intrinsic fluctuation. Multiplying their derivative scales, $G\Lambda^3$ and $\sqrt G\,\Lambda^2$, gives $G^{3/2}\Lambda^5$. Whether this product survives averaging depends on their correlations: its ensemble mean vanishes if the fluctuations are independent and each has zero mean, although a single finite domain can retain a residual.

\subsection{Source and curvature terms}

The source and curvature terms illustrate a further issue: the Einstein equations constrain which fluctuations can occur together. Consider the expansion constraint about Minkowski spacetime, where the background expansion and shear vanish. Use a superscript ``$(1)$'' for terms linear in the perturbations. The squared expansion and shear have no linear term, so the constraint requires ${}^{(3)}R^{(1)}=16\pi G\,\Delta\rho^{(1)}$. The corresponding density and curvature terms in Eq.~\eqref{ecc1} cancel: $8\pi G\,\Delta\rho^{(1)}-\tfrac12{}^{(3)}R^{(1)}=0$. This is a cancellation in the expansion constraint at one perturbative order. It does not settle what remains at higher orders or in the acceleration equation.

To see how averaging enters at the next perturbative order, consider a source scalar $X$ equal to $\rho$ or $f$, and write $\Delta X=X-\langle X\rangle$. Define $\epsilon_X$ as the spatial average of $\Delta X$ computed with the unperturbed volume element, divided by $\Lambda^4$. For example, suppose two cells have equal reference volumes and opposite deviations of equal magnitude. Their reference average is zero. If the positive cell instead accounts for $51\%$ of the proper volume and the negative cell for $49\%$, the proper-volume average is positive, equal to $2\%$ of the fluctuation magnitude. In addition, $X$ itself can depend on the perturbed metric. Writing $b_{X1}$ and $b_{X2}$ for dimensionless coefficients of these effects, the allowed terms have the form
\begin{align}
G\langle\Delta X\rangle_{\mathcal D}={}&G\Lambda^4\epsilon_X+b_{X1}G^{3/2}\Lambda^5
\nonumber\\
&+b_{X2}G^2\Lambda^6+\cdots .
\label{eq:uv-main-source}
\end{align}
To see the origin of the last two terms, multiply each metric-derivative estimate by the microscopic length $\Lambda^{-1}$. This gives a possible fractional change in volume of order $\sqrt G\,\Lambda$ for intrinsic fluctuations or $G\Lambda^2$ for induced ones. Multiplying by the source scale $G\Lambda^4$ gives the mixed and induced powers in Eq.~\eqref{eq:uv-main-source}. A larger domain may reduce sampling scatter in $\epsilon_X$ without eliminating a systematic correlation with the volume element.

For spatial curvature, let $\bar R_{\mathcal D}$ denote the background contribution and $B_{\mathcal D}$ the average linear perturbation with the background volume weights. On a flat reference slice, this linear curvature is a spatial divergence, so its integral depends only on the boundary and vanishes for periodic boundaries. Let the dimensionless coefficients $r_0$, $r_1$, and $r_2$ weight intrinsic pairs, a mixed intrinsic--induced pair, and induced pairs, respectively. Then the corresponding estimate is
\begin{align}
\langle{}^{(3)}R\rangle_{\mathcal D}
={}&\bar R_{\mathcal D}+B_{\mathcal D}+r_0G\Lambda^4
\nonumber\\
&+r_1G^{3/2}\Lambda^5+r_2G^2\Lambda^6+\cdots .
\label{eq:uv-main-curvature}
\end{align}
The powers identify possible dependences on the high-energy new-physics scale. The coefficients can have either sign or vanish, and the constraint prevents the density and curvature terms from being chosen independently.

\section{Conclusions and discussions}

In this paper, our main contribution is a conceptual leap rather than a technical advance. We do not propose a new resolution to the cosmological constant problem; rather, we ask a question that is usually overlooked in the literature: the conventional formulation considers only the gravitational response to the mean vacuum stress–energy, but is resolving the mean alone sufficient? The local stress-energy of matter fields fluctuates, and gravity has intrinsic geometric fluctuations of its own. Because the Einstein equations are nonlinear, these fluctuations generate additional terms in the domain-averaged Friedmann equations. The terms can be sensitive to short-distance physics and can enter with opposite signs. A viable resolution must therefore explain why their combined contributions to both the expansion rate and the acceleration are sufficiently small.

In future studies, a first test is to calculate these terms together in a concrete model and determine how much survives their cancellation. Appendix~\ref{app:explicit-cutoff} gives a preliminary example. On the chosen initial slice, spatial averaging suppresses the squared domain expansion rate, while shear leaves a negative, cutoff-dependent contribution to the mean acceleration. A more complete calculation would specify a vacuum state and evaluate the stress correlations and the induced metric response using a common renormalization prescription. At a given averaging scale, this would determine the mean and variance of each correction, together with the covariances that govern the variance of their sum.

Further, one can test how closely the domain expansion tracks observations by following light with a wavelength longer than the microscopic fluctuation scale. The frequency shift accumulated along a light path can be compared directly with the redshift predicted by the domain scale factor. Including optical focusing would extend the test to the observed distance–redshift relation.

Controlling the net gravitational effect of quantum vacuum fluctuations is more demanding than canceling the mean vacuum contribution alone. Including fluctuations may therefore appear to make the cosmological constant problem harder to solve. However, it is possible that the full nonperturbative spacetime dynamics in the presence of fluctuations may make the problem easier to solve. In the absence of fluctuations, $\lambda_b$ and $8\pi G\langle\rho\rangle$ must combine to yield a small value of $\lambda_{\mathrm{eff}}$, through fine-tuning or some other mechanism. With fluctuations, the domain-averaged Friedmann equations \eqref{eq:domain-hamiltonian} and \eqref{eq:domain-acceleration-fluctuations} offer another possibility: each term on the right-hand side of \eqref{eq:domain-hamiltonian} and \eqref{eq:domain-acceleration-fluctuations} may be individually large, yet their correlated evolution may yield a small total expansion rate and acceleration. These terms depend on the evolving metric. The central question is whether this evolution selects and maintains the required cancellation for generic initial data without additional fine-tuning. This direction deserves further study.

\begin{acknowledgments}
We thank Ted Jacobson and Bill Unruh for valuable discussions. This work is supported by the National Key Research and Development Program of China under Grants (No. 2021YFC2203004 and No. 2021YFA0718304), and by the National Natural Science Foundation of China under Grants (No. 12422502, No. 12547110, No. 12588101, No. 12235019, and No. 12447101).
\end{acknowledgments}

\appendix

\setcounter{secnumdepth}{2}

\section{Domain-averaged equations}
\label{app:domain-acceleration}

The acceleration of a domain scale factor is not, in general, the average of the local acceleration. To see where the difference enters, we first write the Einstein equations at a point and then differentiate the proper-volume average over the domain.

\paragraph{Local expansion and curvature.}
Use the synchronous metric~\eqref{general metric} before caustics form. The observers normal to its constant-time slices follow hypersurface-orthogonal geodesics. In their frame the energy density is $\rho=T_{00}$ and the mean principal pressure is $p=g^{ij}T_{ij}/3$. Split the expansion tensor $K_{ij}=\dot g_{ij}/2$ into its trace and shear, $K_{ij}=Hg_{ij}+\sigma_{ij}$. With indices raised by $g^{ij}$, its trace is $K=g^{ij}K_{ij}=3H$ and its squared norm is $K_{ij}K^{ij}=3H^2+2\sigma^2$, where $\sigma^2=\sigma_{ij}\sigma^{ij}/2$. The time-time Ricci component and the Hamiltonian constraint then read
\begin{align}
R_{00}&=-\dot K-K_{ij}K^{ij}\nonumber\\
      &=4\pi G(\rho+3p)-\lambda_b,\\
{}^{(3)}R+K^2-K_{ij}K^{ij}&=16\pi G\rho+2\lambda_b .
\end{align}
Here ${}^{(3)}R$ is the scalar curvature of the spatial slice. Substituting the trace and squared norm gives the local acceleration and expansion equations, respectively:
\begin{align}
\dot H+H^2&=\frac{\lambda_b}{3}-\frac{4\pi G}{3}(\rho+3p)-\frac23\sigma^2,
\label{eq:app-local-acceleration}\\
3H^2&=\lambda_b+8\pi G\rho-\frac12{}^{(3)}R+\sigma^2.
\label{eq:app-local-hamiltonian}
\end{align}

\paragraph{Averaging over an evolving volume.}
For a domain $\mathcal D$ with fixed coordinate boundary, the proper-volume density $J=\sqrt{\det g_{ij}}$ obeys $\dot J/J=g^{ij}\dot g_{ij}/2=3H$. Integrating over the domain gives $\dot V_{\mathcal D}/V_{\mathcal D}=3\langle H\rangle_{\mathcal D}$ for its proper volume $V_{\mathcal D}$. Since $a_{\mathcal D}$ is proportional to $V_{\mathcal D}^{1/3}$, its expansion rate is $H_{\mathcal D}=\langle H\rangle_{\mathcal D}$. For any scalar $X$, differentiating the numerator and denominator of Eq.~\eqref{eq:app-avg-definitions} gives
\begin{align}
\frac{\mathrm{d}}{\mathrm{d}t}\langle X\rangle_{\mathcal D}
={}&\langle\dot X\rangle_{\mathcal D}
+3\bigl(\langle HX\rangle_{\mathcal D}
-\langle H\rangle_{\mathcal D}\langle X\rangle_{\mathcal D}\bigr).
\label{eq:app-average-commutator}
\end{align}
The last term is present because a faster-expanding volume element gains weight in the average.
Setting $X=H$ gives $\dot H_{\mathcal D}=\langle\dot H\rangle_{\mathcal D}+3\operatorname{Var}_{\mathcal D}(H)$. Using $\langle H^2\rangle_{\mathcal D}=H_{\mathcal D}^2+\operatorname{Var}_{\mathcal D}(H)$ then gives
\begin{equation}
\frac{\ddot a_{\mathcal D}}{a_{\mathcal D}}=\langle\dot H+H^2\rangle_{\mathcal D}+2\operatorname{Var}_{\mathcal D}(H).
\end{equation}
Inserting Eq.~\eqref{eq:app-local-acceleration} yields the domain acceleration equation~\eqref{eq:domain-acceleration-fluctuations}. For the domain constraint~\eqref{eq:domain-hamiltonian}, average Eq.~\eqref{eq:app-local-hamiltonian} directly. Moving $3\operatorname{Var}_{\mathcal D}(H)$ to the right-hand side explains why the variance enters the constraint with the opposite sign. Both results allow anisotropic stress and nonzero momentum density; the normal observers need not follow the matter flow. Separating out the reference vacuum mean gives Eqs.~\eqref{ecc1} and~\eqref{ecc2}.

\section{Shear evolution}
\label{app:shear-evolution}

Shear describes the part of the local expansion that changes shape. To obtain its evolution, we isolate the trace-free part of the tidal curvature $R_{0i0j}$ seen by the synchronous observers. Spatial indices are raised with $g^{ij}$, and a dot denotes a time derivative at fixed spatial coordinates. In our sign convention, the expansion tensor is $K_{ij}=\dot g_{ij}/2=Hg_{ij}+\sigma_{ij}$. The synchronous connection coefficients $\Gamma^0{}_{ij}=K_{ij}$ and $\Gamma^i{}_{0j}=K^i{}_j$ give
\begin{align}
R_{0i0j}
&=-\dot K_{ij}+K_{ik}K^k{}_j\nonumber\\
&=-(\dot H+H^2)g_{ij}-\dot\sigma_{ij}
  +\sigma_{ik}\sigma^k{}_j .
\end{align}
The terms proportional to $H\sigma_{ij}$ cancel here because differentiating $Hg_{ij}$ also differentiates the spatial metric.

For any spatial tensor $S_{ij}$, write $S_{ij}^{\rm TF}=S_{ij}-g_{ij}g^{kl}S_{kl}/3$ for its trace-free part. Let $C_{0i0j}$ denote the Weyl tidal tensor, $R_{\mu\nu}$ the Ricci tensor, and $R$ the spacetime Ricci scalar. The four-dimensional curvature decomposition reads
\begin{align}
R_{0i0j}&=C_{0i0j}-\tfrac12 R_{ij}
 +\left(\tfrac12 R_{00}+\tfrac16 R\right)g_{ij}.
\end{align}
Its spatial trace gives the curvature entering the local acceleration equation~\eqref{eq:app-local-acceleration}; its trace-free part is $C_{0i0j}-R_{ij}^{\rm TF}/2$. To take the same projection in the first expression for $R_{0i0j}$, one must account for the changing inverse metric: differentiating $g^{ij}\sigma_{ij}=0$ with $\dot g^{ij}=-2K^{ij}$ gives $g^{ij}\dot\sigma_{ij}=4\sigma^2$, whereas $g^{ij}\sigma_{ik}\sigma^k{}_j=2\sigma^2$. The difference of these traces supplies the isotropic term $2g_{ij}\sigma^2/3$ when solving for $\dot\sigma_{ij}$.

Finally, the spatial Einstein equations imply $R_{ij}^{\rm TF}=8\pi G T_{ij}^{\rm TF}$. The terms proportional to the metric, including the cosmological constant, drop out of this projection. Substitution gives
\begin{align}
\dot\sigma_{ij}={}&\sigma_{ik}\sigma^k{}_j+\frac23g_{ij}\sigma^2-C_{0i0j}\nonumber\\
&+4\pi G\left(T_{ij}-\frac13g_{ij}g^{kl}T_{kl}\right).
\label{shear evolution}
\end{align}
Thus the Weyl tidal field and the anisotropic part of the matter stress both enter the evolution. Eq.~\eqref{shear evolution} is for the covariant coordinate components $\sigma_{ij}$ and requires no assumption of spatial homogeneity.

\section{Redshift and optical expansion}
\label{app:observation}

Consider a signal emitted at proper time $t_1$ and received at $t_2$ by synchronous observers, who measure frequencies $\omega_{\rm em}$ and $\omega_{\rm rec}$, respectively. Under what conditions does the ratio $a_{\mathcal D}(t_2)/a_{\mathcal D}(t_1)$ approximate the measured redshift factor $1+z_{1\to2}$? We assume statistical homogeneity and isotropy on macroscopic constant-proper-time hypersurfaces and choose a domain large enough to provide representative volume averages. We first consider the frequency shift along a ray where geometrical optics applies, then consider a signal whose wavelength exceeds the microscopic correlation length.

\paragraph{Frequency along a ray.}
Let $\gamma$ label a null ray with wave vector $k^\mu$. A synchronous observer measures the frequency $\omega=k^0$ and the spatial direction $e^i=k^i/k^0$. The null condition gives $g_{ij}e^ie^j=1$. For the metric~\eqref{general metric}, the connection component $\Gamma^0{}_{ij}=K_{ij}$ is the local expansion tensor. The time component of the geodesic equation therefore gives the fractional frequency change along the ray:
\begin{equation}
\frac{\mathrm{d}\ln\omega}{\mathrm{d}t}=-K_{ij}e^ie^j=-H-\sigma_{ij}e^ie^j .
\end{equation}
Define the ray redshift by $1+z_{\rm ray}=\omega(t_1)/\omega(t_2)$. In the integral for $\ln(1+z_{\rm ray})$, add and subtract the domain expansion rate $H_{\mathcal D}=\dot a_{\mathcal D}/a_{\mathcal D}$. Integrating $H_{\mathcal D}$ gives the logarithm of the scale-factor ratio. Denote the remaining integral along the ray by $\Delta_\gamma$. Then
\begin{align}
1+z_{\rm ray}&=\frac{a_{\mathcal D}(t_2)}{a_{\mathcal D}(t_1)}e^{\Delta_\gamma},\\
\Delta_\gamma&=\int_{t_1}^{t_2}[H-H_{\mathcal D}+\sigma_{ij}e^ie^j]_\gamma\,\mathrm{d}t.
\label{eq:obs_ray_redshift}
\end{align}
The subscript $\gamma$ means that the local quantities are evaluated on the ray. For an isotropic angular average at a point, $\langle e^ie^j\rangle_\Omega=g^{ij}/3$, and the shear has zero trace. Averaging first over directions and then over proper volume thus gives $\langle K_{ij}e^ie^j\rangle_{\mathcal D,\Omega}=\langle H\rangle_{\mathcal D}=H_{\mathcal D}$. A propagating signal need not give equal weight to all directions or sample spatial points in proportion to proper volume. Statistical homogeneity and isotropy alone do not eliminate correlations between the ray and the geometry it traverses~\cite{Rasanen:2009uw}.

\paragraph{Frequency after averaging over microscopic structure.}
For the signal of interest, we assume the wavelength hierarchy
\begin{equation}
\ell_{\rm micro}\sim\Lambda^{-1}\ll \lambda_\gamma \ll L_{\rm mac},
\label{eq:obs_scale_hierarchy}
\end{equation}
where $\ell_{\rm micro}$ is the microscopic correlation length and $L_{\rm mac}$ is the macroscopic variation scale. Because the photon wavelength $\lambda_\gamma$ exceeds $\ell_{\rm micro}$, the ray calculation on the microscopic metric does not apply directly. Suppose the signal has a well-defined effective carrier frequency $\omega_\gamma$ after averaging over this structure. Denote the residual in its logarithmic frequency-loss rate relative to $H_{\mathcal D}$ by $r_\gamma$, and its accumulation between emission and reception by $\epsilon_\gamma$:
\begin{equation}
\frac{\mathrm{d}\ln\omega_\gamma}{\mathrm{d}t}=-H_{\mathcal D}-r_\gamma,
\qquad \epsilon_\gamma=\int_{t_1}^{t_2}r_\gamma\,\mathrm{d}t.
\label{eq:obs_effective_transport}
\end{equation}
The residual includes correlations between the electromagnetic field and the geometry. Its integral need not equal the ray correction $\Delta_\gamma$. Integration gives the effective signal redshift $1+z_{1\to2}=[a_{\mathcal D}(t_2)/a_{\mathcal D}(t_1)]e^{\epsilon_\gamma}$. For the scale-factor ratio to describe typical measured redshifts, the signal must sample the domain expansion with negligible accumulated bias and variance. Establishing this requires control of field--geometry correlations when averaging Maxwell's equations.

For a fixed macroscopic history, let $\mathbb E$ and $\operatorname{Var}$ denote the expectation and variance over microscopic realizations and representative signals. Define $m(t)=\mathbb E[r_\gamma(t)]$ and $C(t,t')=\operatorname{Cov}(r_\gamma(t),r_\gamma(t'))$. The accumulated bias and variance are
\begin{align}
\mathbb E[\epsilon_\gamma]&=\int_{t_1}^{t_2}m(t)\,\mathrm{d}t,\\
\operatorname{Var}(\epsilon_\gamma)&=\int_{t_1}^{t_2}\!\mathrm{d}t\int_{t_1}^{t_2}\!\mathrm{d}t'\,C(t,t').
\end{align}
If $|\mathbb E[\epsilon_\gamma]|\ll1$ and $\operatorname{Var}(\epsilon_\gamma)\ll1$, then $|\epsilon_\gamma|\ll1$ for typical signals. The emitted and received frequencies then satisfy
\begin{equation}
1+z_{1\to2}\equiv \frac{\omega_{\rm em}}{\omega_{\rm rec}}\simeq\frac{a_{\mathcal D}(t_2)}{a_{\mathcal D}(t_1)}.
\label{eq:obs_redshift}
\end{equation}
A zero mean alone leaves the scatter unrestricted, and a short correlation time alone does not bound the accumulated shift.

\paragraph{Expansion rate inferred over an interval.}
Define the optical expansion rate $H_{{\rm opt},\gamma}\equiv-\mathrm{d}\ln\omega_\gamma/\mathrm{d}t$ and let an overbar denote a time average over the interval $\Delta t=t_2-t_1$. Eq.~\eqref{eq:obs_effective_transport} gives
\begin{equation}
\overline H_{{\rm opt},\gamma}-\overline H_{\mathcal D}=\frac{\epsilon_\gamma}{\Delta t}.
\end{equation}
For agreement to within a prescribed rate accuracy $\delta H$, the corresponding conditions are $|\mathbb E[\epsilon_\gamma]|\ll\delta H\,\Delta t$ and $\operatorname{Var}(\epsilon_\gamma)\ll(\delta H\,\Delta t)^2$. Thus, a rate comparison requires a time interval as well as a specified accuracy. A small integrated frequency correction can coexist with a large instantaneous rate correction. Shear and expansion fluctuations also enter the domain equations quadratically and can affect the expansion history even when their direct optical effect is small. Predicting distances additionally requires optical focusing.

\section{Detailed cutoff estimates}
\label{app:cutoff-estimates}

We first estimate the metric response on the shortest length and time retained in the model, $\Lambda^{-1}$. We then ask which products of these fluctuations can enter the domain equations. Throughout, $G\Lambda^2\ll1$, the reference geometry varies slowly on the microscopic scale, and we follow the response over one correlation time. We assume no enhancement from the source spectrum, from resonance, or from growth over many correlation times.

\paragraph{Metric amplitudes.}
Let $h_{ij}$ be a dimensionless metric perturbation and $h$ the characteristic size of a component in a local orthonormal frame. Subscripts $\mathrm{ind}$ and $\mathrm{int}$ denote the matter-induced and intrinsic parts, respectively; superscripts $(1)$ and $(2)$ denote perturbative order. At the microscopic scale a derivative $\partial$ supplies a factor $\Lambda$. For a stress fluctuation of amplitude $\Delta T\sim\Lambda^4$, the schematic linear equation $\partial^2 h_{\rm ind}\sim G\Delta T$ thus gives $h_{\rm ind}\sim G\Delta T/\Lambda^2$; here $\partial^2$ denotes two derivatives. For the intrinsic part, Wheeler's estimate at the same resolution gives $\partial h_{\rm int}\sim\sqrt G\,\Lambda^2$. The two estimates are therefore
\begin{equation}
h_{\rm ind}\sim G\Lambda^2, \qquad 
h_{\rm int}\sim\sqrt G\,\Lambda, \qquad 
\partial h\sim\Lambda h.
\label{eq:uv-amplitudes}
\end{equation}
These are component amplitudes. Whether a particular trace, spatial average, or cross correlation is nonzero depends on the tensor structure and the state.

\paragraph{Shear and expansion variance.}
Write $\sigma_{\rm ind}$ and $\sigma_{\rm int}$ for characteristic shear amplitudes, and $\delta H_{\rm ind}$ and $\delta H_{\rm int}$ for the corresponding perturbations of the expansion rate. The anisotropic stress in Eq.~\eqref{shear evolution} supplies a forcing of order $G\Lambda^4$. Over one correlation time, it can generate $\sigma_{\rm ind}\sim G\Lambda^3$. Similarly, keeping the leading source term in Eq.~\eqref{eq:app-local-acceleration} gives $\delta\dot H_{\rm ind}\simeq-4\pi G\Delta f/3$. Taking $|\Delta f|\sim\Lambda^4$ gives $|\delta H_{\rm ind}|\sim G\Lambda^3$. If these amplitudes set the typical shear and the spatial spread of the expansion, squaring gives the $G^2\Lambda^6$ estimates in Eq.~\eqref{eq:uv-main-quadratic}. A spatial mean of squares has no independent-cell suppression of the kind that applies to a signed mean. The full shear response also depends on correlations between Weyl curvature and the source.

Intrinsic shear can have squared amplitude $\sigma_{\rm int}^2\sim(\partial h_{\rm int})^2\sim G\Lambda^4$. A product of intrinsic and induced shear can thus contribute at order $G^{3/2}\Lambda^5$. Its ensemble mean vanishes for independent sectors with zero mean, though its spatial average in a finite domain can fluctuate.

The expansion rate measures volume change, so an intrinsic variance $\operatorname{Var}_{\mathcal D}(H)\sim G\Lambda^4$ requires a fluctuating trace at first order. For a transverse-traceless (TT) perturbation $h_{ij}^{\rm TT}$, the linear rate in the local frame is $\delta H_{\rm int}^{(1)}=\partial_t h_{ii}^{\rm TT}/6=0$. The first possible rate perturbation is then quadratic, of order $h_{\rm int}\partial h_{\rm int}\sim G\Lambda^3$; squaring gives a possible variance of order $G^2\Lambda^6$ under the same short-time assumptions. To enter the domain equations, the shear and variance estimates must be combined with their respective coefficients: $+1,-3$ in Eq.~\eqref{ecc1} and $-2,+6$ in Eq.~\eqref{ecc2}.

\paragraph{Signed source averages.}
For either $X=\rho$ or $X=f$, write $\Delta X=X-\langle X\rangle$. A domain average of this deviation weights each point by its proper-volume density $J$. To isolate the effect of that weight, let $\bar J$ be the reference volume density and write $J=\bar J(1+j)$, so $j$ is the fractional volume perturbation. In this appendix, the overbar denotes the spatial average with the reference weight: for any scalar $Y$,
\begin{align}
\bar V_{\mathcal D}&=\int_{\mathcal D}\bar J\,\mathrm{d}^3x,\qquad
\overline Y=\frac{1}{\bar V_{\mathcal D}}\int_{\mathcal D}Y\bar J\,\mathrm{d}^3x . 
\end{align}
The proper-volume average is the ratio $\overline{(1+j)\Delta X}/(1+\bar j)$. Expanding the denominator to first order gives
\begin{align}
\langle\Delta X\rangle_{\mathcal D}
={}&\overline{\Delta X}+\overline{j\Delta X}
-\bar j\,\overline{\Delta X}+O(j^2\Delta X).
\label{eq:uv-source-weighting}
\end{align}
The first term is the signed average on the reference geometry. The next two terms form the covariance of $j$ and $\Delta X$ with respect to the reference volume. Define $\epsilon_X=\overline{\Delta X}/\Lambda^4$. If the induced volume perturbation $j_{\rm ind}\sim G\Lambda^2$ is correlated with $\Delta X$, its covariance can contribute $G^2\Lambda^6$ to $G\langle\Delta X\rangle_{\mathcal D}$. An intrinsic volume perturbation $j_{\rm int}\sim\sqrt G\,\Lambda$ correlated with the matter source instead permits $G^{3/2}\Lambda^5$. This latter volume contribution vanishes in the ensemble mean for independent centered sectors; it vanishes at linear order in the intrinsic perturbation for TT modes, for which $j_{\rm int}^{(1)}=0$. The metric dependence of the source itself can supply terms of the same order.

For comparison, suppose the reference domain contains $N\sim\bar V_{\mathcal D}\Lambda^3$ independent cells with zero-mean fluctuations of typical amplitude $\Lambda^4$. With $\mathrm{rms}$ denoting root-mean-square amplitude, independent sampling gives
\begin{align}
\epsilon_{X,\rm rms}&\sim N^{-1/2},\qquad
(G\overline{\Delta X})_{\rm rms}
\sim\frac{G\Lambda^4}{\sqrt N}
\sim\frac{G\Lambda^{5/2}}{\sqrt{\bar V_{\mathcal D}}}.
\end{align}
This estimate applies to the first term of Eq.~\eqref{eq:uv-source-weighting}. Vacuum correlations and the choice of averaging window can change its scaling; in particular, fluctuations of an integrated observable can scale with boundary area~\cite{Brustein:2003gd}. A nonzero volume--source covariance need not decrease like independent sampling noise. To obtain the source contributions in Eqs.~\eqref{ecc1} and~\eqref{ecc2}, multiply Eq.~\eqref{eq:uv-main-source} by $8\pi$ for $X=\rho$ and by $-4\pi$ for $X=f$.

\paragraph{Spatial curvature.}
For a flat reference spatial metric, use Cartesian coordinates with $\partial_i=\partial/\partial x^i$ and spatial Laplacian $\partial^2=\delta^{ij}\partial_i\partial_j$. The first two orders of the spatial scalar curvature are
\begin{align}
{}^{(3)}R^{(1)}&=\partial_i\partial_jh_{ij}-\partial^2h_{ii},\\
{}^{(3)}R^{(2)}&=O\!\left(h\partial^2h,(\partial h)^2\right).
\label{eq:uv-curvature-expansion}
\end{align}
The induced linear curvature has local amplitude $\Lambda^2 h_{\rm ind}\sim G\Lambda^4$. Its reference-volume average, however, is an integral of a divergence. Let $B_{\mathcal D}$ denote this average, $n_i$ the outward unit normal to $\partial\mathcal D$, and $\mathrm{d}A$ the reference area element. The divergence theorem gives
\begin{equation}
B_{\mathcal D}=\frac1{\bar V_{\mathcal D}}\oint_{\partial\mathcal D}n_i(\partial_jh_{ij}-\partial_i h_{jj})\,\mathrm{d}A,
\label{eq:uv-curvature-boundary}
\end{equation}
so $B_{\mathcal D}=0$ for periodic boundaries. The generic intrinsic linear amplitude $\Lambda^2 h_{\rm int}\sim\sqrt G\,\Lambda^3$ likewise enters only through $B_{\mathcal D}$ at this order. For TT perturbations, the linear curvature itself vanishes by transversality and tracelessness.

At quadratic order, there are bulk contributions both from the curvature and from perturbing its volume weight. A pair of intrinsic perturbations can yield $G\Lambda^4$, a correlated intrinsic--induced pair can yield $G^{3/2}\Lambda^5$, and a pair of induced perturbations can yield $G^2\Lambda^6$. Eq.~\eqref{eq:uv-main-curvature} lists these powers separately from the background curvature $\bar R_{\mathcal D}$. Higher-order response can modify their coefficients; the estimates determine neither the signs of those coefficients nor whether they vanish.

\paragraph{The constraint and the net correction.}
The domain curvature cannot be chosen independently of the domain density, shear, and expansion. Solving Eq.~\eqref{ecc1} for the average curvature gives the exact constraint
\begin{align}
\langle{}^{(3)}R\rangle_{\mathcal D}={}&2\lambda_{\mathrm{eff}}+16\pi G\langle\Delta\rho\rangle_{\mathcal D}+2\langle\sigma^2\rangle_{\mathcal D}\nonumber\\
&-6\operatorname{Var}_{\mathcal D}(H)-6H_{\mathcal D}^2
\label{eq:uv-curvature-constraint}
\end{align}
which any joint distribution of these quantities must obey. In particular, cancellations enforced by this constraint must be retained when computing the total response.

For either Eq.~\eqref{ecc1} or Eq.~\eqref{ecc2}, let $Z_a$ denote one additional term beyond $\lambda_{\rm eff}$, with its sign and coefficient included, and let $Q=\sum_aZ_a$ be their sum for that equation. Write $\mathbb E$ for ensemble expectation over the constrained joint distribution, and $\mathcal C_{ab}=\operatorname{Cov}(Z_a,Z_b)$ for the covariance of terms $a$ and $b$. The squared mean of $Q$ and its variance enter its mean square separately:
\begin{equation}
\mathbb E[Q^2]=\left(\sum_a\mathbb E[Z_a]\right)^2+\sum_{ab}\mathcal C_{ab}.
\label{eq:uv-net-covariance}
\end{equation}
Large cutoff-sensitive terms thus raise a naturalness question, but their sizes alone do not determine the size of $Q$. A cancellation $\sum_a\mathbb E[Z_a]=0$ removes only the first term of Eq.~\eqref{eq:uv-net-covariance}. Exact cancellation in almost every realization also requires $\sum_{ab}\mathcal C_{ab}=0$: the fluctuations of the individual terms must cancel in the sum. Observations require a sufficiently small macroscopic residual, rather than exact vanishing. Its suppression, whether by small individual contributions or by correlations between them, must follow from dynamics consistent with the constraint.

\section{Maxwell, Dirac and graviton contributions with a physical cutoff}
\label{app:explicit-cutoff}

Can a large region have a small expansion rate while its volume scale factor has an appreciable acceleration? Consider a small sphere of freely falling observers. A tidal field can change both the volume of the sphere and its shape. Faster-expanding regions acquire a larger share of the volume, so the spatial variance of the expansion contributes positively to the acceleration of the domain scale factor. Shear contributes negatively [Eq.~\eqref{Fbr def}]. For the Maxwell, Dirac and graviton fluctuations considered here, shear outweighs the expansion variance. A broad domain can therefore have little net expansion and still have a negative mean acceleration on the initial slice.

In the fluctuating-source model of Eq.~\eqref{fluctuating Einstein equations}, we perturb Minkowski spacetime with one Maxwell field, one four-component Dirac field of mass $m$, and two free transverse-traceless (TT) graviton polarizations. Their symmetrized vacuum two-point functions specify the covariances of the matter stress and the free TT metric~\cite{Hu:2008rga}. In the observers' frame we cut off the physical momentum of each matter quantum at $\Lambda$ and that of each free graviton at $\Lambda_g$, with $G(\Lambda^2+m^2)\ll1$ and $G\Lambda_g^2\ll1$. For the matter-induced geometry we use the stationary retarded response. The observers' expansion and shear on the initial slice $t_0$ arise from tides acting before $t_0$. Their linear statistics are invariant under time translations. We set any additional time-independent deformation rate to zero.

At $t_0$ we label the observers by equal proper volumes, so $J(t_0)=1$. A normalized Gaussian weight $W_L\propto\exp[-|\mathbf x|^2/(2L^2)]$ of width $L$ stays attached to the same observers. Their weighted volume is $V_L=\int W_LJ\,\mathrm d^3x$, their scale factor is $a_L=V_L^{1/3}$, and $H_L=\langle K\rangle_L/3$, where $K=3H$ and $\langle\cdot\rangle_L$ uses the proper-volume weight $W_LJ/V_L$.

To isolate the response to fluctuations, we set $\lambda_{\rm eff}=0$ and match the ensemble means of the measured density and pressure to their reference values at $t_0$. Thus $\mathbb E\langle\Delta\rho\rangle_L=\mathbb E\langle\Delta f\rangle_L=0$, with $f=\rho+3p$ and $\mathbb E$ denoting the ensemble average. Matching the pressure matters because a spatial cutoff selects a frame. For example, the regulated photon vacuum has $p_\gamma=\rho_\gamma/3$. Canceling the bare density with $\lambda_b$ alone leaves $-12\pi G\sum_X(\rho_X+p_X)$ in the acceleration equation. For the stationary massless source, stress conservation keeps $\mathbb E[V_L\langle\Delta\rho\rangle_L]$ constant through quadratic order. If the effective stress deviation remains traceless to this order, $\Delta f=2\Delta\rho$, and setting that constant to zero supplies both initial matching conditions.

We retain terms quadratic in the prescribed linear fluctuations. Let $K_X^{(1)}$ be the linear expansion trace due to field $X$, and let $Q_{X,L}=\mathbb E[\langle K_X^{(1)}\rangle_L^2]/3$ measure its contribution to the squared domain expansion rate. We take the three sectors to be independent. Their linear fluctuations have zero mean, so cross terms vanish in the ensemble average. For massless matter the two averaged equations on the initial slice give
\begin{align}
 \mathbb E[3H_L^2]&=Q_L,\label{eq:explicit-main-rate}\\
 \mathbb E\!\left[3\frac{\ddot a_L}{a_L}\right]
 &=-F-\tfrac23 F-Z-2Q_L,\label{eq:explicit-main-accel}
\end{align}
where $F=G^2\Lambda^6/\pi^2$, $Z=G\Lambda_g^4/\pi$, and $Q_L=Q_{\gamma,L}+Q_{\psi,L}$. The first three terms in Eq.~\eqref{eq:explicit-main-accel} come from the Maxwell, Dirac and graviton fields, respectively. The table compares the local expansion square $\tfrac23\mathbb E\langle(K_X^{(1)})^2\rangle_L$ with the longitudinal and TT parts of the squared shear $2\mathbb E\langle\sigma_X^2\rangle_L$. The last column subtracts both shear terms from the expansion term. The units are $F$ for matter and $Z$ for gravitons.
\begin{center}
\small
\setlength{\tabcolsep}{3pt}
\renewcommand{\arraystretch}{1.5}
\begin{tabular}{@{}lrrrr@{}}
\hline
Field & Expansion & Long. shear & TT shear & Net\\
\hline
Maxwell & 0.0942 & 0.6578 & 0.4363 & $-1$\\
Dirac ($m=0$) & 0.0138 & 0.2361 & 0.4444 & $-2/3$\\
Gravitons & 0 & 0 & 1 & $-1$\\
\hline
\end{tabular}
\end{center}

Why do the local terms survive only in the acceleration equation? Let $U$ denote the excess of the squared shear over the local expansion square, summed over fields. The Hamiltonian constraint [Eq.~\eqref{eq:app-local-hamiltonian}] fixes the spatial curvature in each realization. At linear order it gives $\,{}^{(3)}R^{(1)}=16\pi G\Delta\rho^{(1)}$. At quadratic order, matching the mean density gives $\mathbb E\langle{}^{(3)}R\rangle_L=U$. The curvature term $-U/2$ in Eq.~\eqref{ecc1} then cancels the local kinematical term $+U/2$, leaving $Q_L$. In Eq.~\eqref{ecc2}, shear and expansion variance enter directly. Their local terms sum to $-U$, and subtracting the squared domain mean in the variance gives $-2Q_L$. A common shift of the cosmological constant cannot reproduce both results.

For both matter fields, the expansion and shear follow from the tidal equation $\dot K_{ij}^{(1)}=-R_{i0j0}^{(1)}$. The retarded solution integrates this tide over time, giving a factor $1/(-i\omega+0^+)$ for a mode $e^{-i\omega t}$. The trace of $K_{ij}^{(1)}$ gives the volume expansion rate, and its trace-free part gives the shear. The same conserved stress matrix element between the vacuum and a two-particle state determines both.

Write the pair amplitude as $K_{ij}^{(1)}=i8\pi G D_{ij}$. For a timelike pair let $S$ be its spatial stress matrix in its rest frame, and choose the observers' $z$ axis along the total momentum $\mathbf k=\mathbf p+\mathbf q$. With $\omega=E_p+E_q$, $E_p=\sqrt{p^2+m^2}$ (or $p$ for a photon), and $s=\omega^2-k^2$, the tidal response is
\begin{equation}
 D=\frac{\omega}{s}M\big(S-\tfrac12 I\,\mathrm{tr}S\big)M,
 \quad M=\mathrm{diag}(1,1,\sqrt{s}/\omega).
 \label{eq:explicit-tide}
\end{equation}
The signed local contribution is proportional to $\mathcal B=\sum(|\mathrm{tr}D|^2-D_{ij}D_{ij}^*)$, summed over spins or polarizations. This contraction weighs the positive local expansion square $\tfrac23(K^{(1)})^2$ against the shear magnitude $2\sigma^2$.

\subsection{Maxwell field}

For two photons with momenta $\mathbf p$ and $\mathbf q$, the electric and magnetic fields in the Maxwell stress determine the matrix $S$ in Eq.~\eqref{eq:explicit-tide}. Summing over the two photon polarizations for each momentum gives
\begin{equation}
 \mathcal B_\gamma=-2(p^2+q^2-2pq c),
 \qquad c=\widehat{\mathbf p}\cdot\widehat{\mathbf q}.
 \label{eq:explicit-photons}
\end{equation}
The right-hand side is $-2|\mathbf p-\mathbf q|^2$. Shear therefore equals or exceeds the local expansion contribution for each photon pair. Averaging over $c$ leaves $-2(p^2+q^2)$. With the factor $1/2!$ for identical photons, the local contribution to $3\ddot a_L/a_L$ is
\begin{equation}
 \frac{2G^2}{\pi^2}\int_0^\Lambda\!\!\int_0^\Lambda
 pq\,[-2(p^2+q^2)]\,\mathrm dp\,\mathrm dq=-F .
 \label{eq:explicit-photon-local}
\end{equation}

To find the domain expansion, we average the trace over the observers before squaring. This weights its power by $e^{-L^2k^2}$, where $\mathbf k=\mathbf p+\mathbf q$. A broad Gaussian domain selects $k\lesssim 1/L$, so photons with large individual momenta contribute only if their momenta nearly cancel. The trace power $\sum|\mathrm{tr}D|^2=2p^2q^2(1+c)^2/(p+q)^2$ vanishes for opposite directions. Integrating it with the Gaussian weight gives
\begin{equation}
 Q_{\gamma,L}\sim\frac{4G^2}{45\pi^2L^6},
 \qquad \Lambda L\gg1 .
 \label{eq:explicit-maxwell-window}
\end{equation}
Thus the Maxwell contribution to the mean acceleration is $-F-2Q_{\gamma,L}$. Only the squared domain mean decreases as the domain widens.

\subsection{Dirac field}

The Dirac stress couples the vacuum to a fermion--antifermion pair. Inserting its stress matrix element in Eq.~\eqref{eq:explicit-tide} and summing over spins gives $\mathcal B_\psi=-pq(3-c)/2$ at $m=0$. The angular mean is $-3pq/2$. Because the particle and antiparticle are distinguishable, the radial weight is twice that for photons. The local contribution is therefore
\begin{equation}
 \frac{4G^2}{\pi^2}\int_0^\Lambda\!\!\int_0^\Lambda
 pq\,(-3pq/2)\,\mathrm dp\,\mathrm dq=-\tfrac23 F .
 \label{eq:explicit-dirac-local}
\end{equation}
The massless Dirac trace power, like the photon trace power, is proportional to $k^4/\omega^2$ at fixed pair orientation in the rest frame. For $m=0$ the spin sum gives $\sum|\mathrm{tr}D|^2=pq(p-q)^2(1+c)/(p+q)^2$. Integrating against the Gaussian gives $Q_{\psi,L}\sim 2G^2/(45\pi^2L^6)$ for $\Lambda L\gg1$. Including the domain mean gives a Dirac contribution of $-2F/3-2Q_{\psi,L}$ to the mean acceleration. For example, at $\Lambda L=10$ the two massless matter fields together give $Q_L\simeq1.22\times10^{-7}F$, while their local contribution remains $-5F/3$.

A Dirac mass preserves the negative sign and suppresses the contribution in the heavy-mass limit. To see this, put $h=m^2+E_pE_q$ and $\delta=E_p-E_q$. For $m>0$ the angular mean obeys
\begin{align}
 \overline{\mathcal B}_\psi
 &=-\tfrac32(E_pE_q-m^2)
 +\frac{m^2\delta^2}{2pq}\ln\frac{h+pq}{h-pq}\nonumber\\
 &\le -\tfrac12(E_pE_q-m^2).
 \label{eq:explicit-angular}
\end{align}
The bound follows from $\ln[(h+pq)/(h-pq)]/(2pq)\le1/(m\omega)$ and $m|\delta|\le E_pE_q-m^2$. Integrating with the positive radial weight $4G^2p^2q^2\,\mathrm dp\,\mathrm dq/(\pi^2E_pE_q)$ gives the local Dirac contribution $b(m/\Lambda)F$. For $m\ll\Lambda$, the leading logarithmic correction to $-2F/3$ is of order $G^2m^2\Lambda^4\ln(\Lambda/m)$ and comes from the induced TT shear. For $m\gg\Lambda$, $b(m/\Lambda)\simeq-2\Lambda^2/(5m^2)$.

For a massive Dirac field the trace power remains finite even for exactly opposite momenta, with $\sum|\mathrm{tr}D|^2=m^2p^2/(2E_p^2)$ at $k=0$. The leading suppression then comes from the momentum volume selected by the Gaussian. At fixed $m>0$ and $\Lambda$, a broad domain gives
\begin{equation}
 Q_{\psi,L}\sim\frac{G^2m^2}{6\pi^{3/2}L^3}
 \int_0^\Lambda\frac{p^4\,\mathrm dp}{(p^2+m^2)^2}.
 \label{eq:explicit-massive-window}
\end{equation}
At $\Lambda\gg m$ the integral grows as $\Lambda$, so the squared expansion rate retains some cutoff dependence even on a broad domain. Including $Q_{\psi,L}$ gives the full Dirac contribution $b(m/\Lambda)F-2Q_{\psi,L}$ to the mean acceleration. The local shear excess for all three fields is then $U=Z+[1-b(m/\Lambda)]F$.

For both massless matter fields, each time derivative of the linear expansion brings a factor of $\omega$. In the acceleration variance this cancels the $\omega^{-2}$ in the trace power. The energy integral grows as $\Lambda$ and the Gaussian momentum integral falls as $L^{-7}$. The resulting scatter in the linear acceleration has variance of order $G^2\Lambda/L^7$. The scatter of the quadratic terms is also needed to infer the acceleration of a typical bundle.

\subsection{Intrinsic gravitons}

A free TT wave stretches a small sphere of observers along one transverse direction and compresses it along the other. Its linear volume expansion vanishes, so $Q_{g,L}=0$. Its shear is $\sigma_{ij}^{(1)}=\dot h_{ij}^{\rm TT}/2$. For a single polarization $\lambda$, the polarization norm $e_{ij}e_{ij}^*=2$ and the vacuum mode amplitude $\sqrt{16\pi G/(2k)}$ give
\begin{align}
 2\mathbb E\langle\sigma_{g,\lambda}^2\rangle_L
 &=\frac14\int_{k\le\Lambda_g}\frac{\mathrm d^3k}{(2\pi)^3}
       \frac{16\pi G}{2k}\,2k^2\nonumber\\
 &=\frac{G\Lambda_g^4}{2\pi}.
 \label{eq:explicit-graviton}
\end{align}
Both polarizations together contribute $-Z$ to the mean acceleration. In the expansion constraint their shear contributes $+Z/2$, compensated by the curvature contribution $-Z/2$.

With intrinsic fluctuations present, a complete calculation at order $G^2$ would further require nonlinear graviton terms. A quadratic expansion trace can enter $H_L^2$, and terms quartic in the free graviton field can contribute at order $G^2\Lambda_g^6$ to the acceleration.

For the free gravitons alone, the mean squared shear is stationary to leading order. The vacuum Raychaudhuri equation then gives $\mathbb E[\dot K_g^{(2)}]=-Z$, so the mean expansion rate decreases for a short time according to
\begin{equation}
 \mathbb E[H_L(t_0+T)-H_L(t_0)]=-ZT/3,
 \qquad ZT^2\ll1 .
 \label{eq:explicit-finite-time}
\end{equation}
Equation~\eqref{eq:explicit-main-accel} gives the ensemble mean on the initial slice. For the combined matter and gravity example, the duration of the mean acceleration depends on how the stress, the proper-volume weights and the geometry evolve together.

\bibliography{refs}

\end{document}